\documentclass[aps,prb,twocolumn,superscriptaddress,nofootinbib,longbibliography,10pt]{revtex4-2}

\usepackage{graphicx}
\usepackage{amsmath,amssymb,bm,physics}
\usepackage[psdextra,colorlinks=true,linkcolor=blue,citecolor=blue,urlcolor=blue]{hyperref}

\newcommand{\ii}{\mathrm{i}}
\newcommand{\Vc}{V_{{c}}}
\newcommand{\xiM}{\xi_{\mathrm{M}}}
\newcommand{\hD}{\hat\Delta}
\newcommand{\cA}{\mathcal{A}}
\newcommand{\E}[1]{\mathbb{E}_{\delta}\left[#1\right]}
\DeclareMathOperator{\arccosh}{arccosh}

\begin{document}

\title{Majorana zero modes and mobility edges in a long-range Kitaev chain with a quasiperiodic potential}

\author{Haining Pan}
\affiliation{Department of Physics, University of Florida, Gainesville, Florida 32611, USA}

\author{Sankar Das Sarma}
\affiliation{Condensed Matter Theory Center and Joint Quantum Institute, Department of Physics, University of Maryland, College Park, Maryland 20742, USA}

\begin{abstract}
A quasiperiodic potential drives the nearest-neighbor Kitaev chain from a topological superconductor with Majorana zero modes into a localized phase.
However, how long-range hopping and pairing affect the relation between topology and bulk localization remains an open question.
In this work, we study the topological transition and the localization transition of a Kitaev chain with exponentially decaying hopping and pairing in a quasiperiodic potential.
We find two topological phases with opposite winding numbers, and a self-duality condition for equal hopping and pairing ranges gives a closed-form upper bound on the potential strength at which either phase can exist.
At intermediate potential strength, extended and localized bulk states alternate in energy, so that no single mobility edge separates them.
Our results show that, when the long-range pairing is sufficiently strong, a quasiperiodic potential can induce a topological phase that does not exist in the pristine chain, and that in both topological phases the localized Majorana zero modes can coexist with multifractal bulk states.
\end{abstract}

\maketitle

\section{Introduction}

Majorana zero modes at the ends of a topological superconducting wire~\cite{kitaev2001unpaired,sarma2015majorana,lutchyn2010majorana,oreg2010helical} are protected by the bulk gap. A potential that localizes the bulk states therefore raises two questions: whether the end modes survive, and how the topological transition relates to localization. In the Aubry--Andr\'e--Harper model~\cite{harper1955single,aubry1980analyticity}, a cosine potential with an irrational wave number localizes all states at once at a critical strength, as a consequence of self-duality~\cite{aubry1980analyticity,jitomirskaya1999metalinsulator}, in contrast to Anderson localization in random potentials~\cite{anderson1958absence}. One-dimensional quasiperiodic models with a mobility edge, an energy that separates extended from localized states, include those of Refs.~\cite{dassarma1988mobility,biddle2010predicted,ganeshan2015nearest}. In the Biddle--Das~Sarma (BD) model~\cite{biddle2010predicted}, the hopping decays exponentially with distance, and a duality transformation yields the mobility edge exactly.

Kitaev chains in quasiperiodic potentials have been studied with nearest-neighbor couplings~\cite{degottardi2013majoranaa,cai2013topological,wang2014effect,wang2016phase}, where the topological superconductor gives way to a localized phase at a critical potential strength set by the hopping and the pairing, and with longer-range couplings, off-diagonal modulations and slowly varying potentials~\cite{degottardi2013majorana,vodola2014kitaev,viyuela2016topological,fraxanet2021topological,fraxanet2022localization,liu2018phase,liu2017fate}. The relation between Majorana modes and mobility edges was examined numerically in Ref.~\cite{cheng2021fate}.
However, an open question is how the interplay of a quasiperiodic potential with exponentially decaying hopping and pairing affects the relation between topology and bulk localization.

{In this work, we study the topological transition and the localization transition of a Kitaev chain with exponentially decaying hopping and pairing in a quasiperiodic potential.
For equal hopping and pairing ranges, the duality transformation of the BD model maps the zero-energy Bogoliubov--de~Gennes (BdG) equation onto a nearest-neighbor recursion, whose Lyapunov exponents determine whether a Majorana zero mode exists at a given end.

We find two topological phases with opposite winding numbers, between which the two Majorana zero modes exchange ends.
The first, topological phase I, is continuously connected to the topological phase of the pristine chain.
The second, topological phase II, does not exist in the pristine chain and is induced by the quasiperiodic potential when the long-range pairing is sufficiently strong.
A self-duality condition gives a closed-form upper bound on the potential strength at which either phase can exist, and we find numerically that this bound is relatively tight.
We then examine how the two phases depend on the pairing strength and on the hopping and pairing ranges, including unequal ranges.
At weak pairing, Bragg scattering by the quasiperiodic potential can close the gap of topological phase I at a potential strength well below this bound.}

{Finally, we study the localization of the bulk states at finite energy through the fractal dimensions of their wave functions.
At intermediate potential strength, extended and localized bulk states alternate in energy, so that no single mobility edge separates them, unlike in the BD model.
In both topological phases, the localized Majorana zero modes can coexist with multifractal bulk states at finite energy.}

The rest of this paper is organized as follows.
Section~\ref{sec:model} introduces the model and methods.
Section~\ref{sec:phase} {presents the topological phase diagram for equal hopping and pairing ranges, including the self-duality bound, the weak-potential expansion, and an exact solution at equal hopping and pairing strengths.}
Section~\ref{sec:range} examines the dependence on the {pairing strength and the} hopping and pairing ranges.
Section~\ref{sec:localization} {studies the localization of the bulk states at finite energy using their fractal dimensions.}
We conclude in Sec.~\ref{sec:conclusion}.
{We define the real space winding number in Appendix~\ref{app:nu} and derive the nearest-neighbor recursion in Appendix~\ref{app:duality}.
We obtain the sum of its Lyapunov exponents in Appendix~\ref{app:avila} and provide a lower bound on the larger one in Appendix~\ref{app:bound}.
We then derive the weak-potential expansion in Appendix~\ref{app:small} and the exact solution for equal hopping and pairing strengths in Appendix~\ref{app:dt}.
Appendix~\ref{app:numerics} describes the numerical methods.
Finally, we estimate the gap closing from Bragg scattering in Appendix~\ref{app:scattering} and define the energy-resolved fractal dimensions in Appendix~\ref{app:Dq}.}

\section{Model and methods}
\label{sec:model}
\subsection{Hamiltonian}
The Hamiltonian of the open chain of $N$ sites is
\begin{equation}\label{eq:H}
    H = \sum_{i\neq j} t_{ij}\, c_i^\dagger c_j + \sum_i \varepsilon_i\, c_i^\dagger c_i + \sum_{i<j}\left(\Delta_{ij}\, c_i^\dagger c_j^\dagger + \mathrm{h.c.}\right),
\end{equation}
where the long-range hopping $t_{ij}= te^{-p(|i-j|-1)}$, the long-range pairing $\Delta_{ij}=\Delta e^{-q(|i-j|-1)}$, and the quasiperiodic potential $\varepsilon_i=V\cos(2\pi\alpha i+\delta)-\mu$ with $\alpha=(\sqrt5-1)/2$. We adopt the convention {of positive} $t,\Delta, p,q$ and non-negative $V$.
In the short-range limit of $p,q\to\infty$, it reduces to the nearest-neighbor Kitaev chain in the Aubry--Andr\'e potential~\cite{cai2013topological};
for $\Delta=0$, it reduces to the BD model~\cite{biddle2010predicted}. 

In the Nambu basis, the BdG Hamiltonian is
\begin{equation}\label{eq:BdG}
H_{\text{BdG}}=\begin{pmatrix} \hat{h} & \hD\\ -\hD & -\hat{h}\end{pmatrix},
\end{equation}
with real symmetric $\hat{h}_{ij}=t_{ij}(1-\delta_{ij})+\varepsilon_i\delta_{ij}$ and real antisymmetric $\hD_{ij}=\Delta_{ij}\,\mathrm{sgn}(j-i)$, so the chain belongs to class BDI.
For a BdG eigenvector $(u,v)$ with energy $E$, the chiral components $w_\pm=u\pm v$ obey
\begin{equation}\label{eq:chiral}
    \cA_\pm w_\pm=E w_\mp,
\end{equation}
where $\cA_\pm=\hat{h}\pm\hD$ satisfy $\cA_-=\cA_+^\intercal$.
Eliminating $w_-$ gives $\cA_+^\intercal\cA_+w_+=E^2w_+$ with $|E|$ being {a} singular value of $\cA_+$.
In a finite open chain, we identify a Majorana pair when the lowest $|E|$ is near zero and the corresponding $w_+$ and $w_-$ are localized at opposite ends.

{To remove the splitting due to overlap between the end modes, we consider a semi-infinite chain. An isolated Majorana mode then has $E=0$, so Eq.~\eqref{eq:chiral} reduces to}
\begin{equation}\label{eq:zero}
\cA_\pm w_\pm=0.
\end{equation}

\subsection{Topology}

At $V=0$ where the translational invariance is restored, we can obtain the BdG Hamiltonian Eq.~\eqref{eq:BdG} in the momentum space through a Fourier transform as $H_{\text{BdG}}(k) = -\Delta(k) \tau_y + h(k) \tau_z$, where $\tau_{y,z}$ are Pauli matrices in Nambu space, with 
\begin{equation}\label{eq:hk}
    h(k)=2t\,\frac{\cos k-e^{-p}}{1-2e^{-p}\cos k+e^{-2p}}-\mu,
\end{equation} and 
\begin{equation}\label{eq:Deltak}
    \Delta(k)=\frac{2\Delta\sin k}{1-2e^{-q}\cos k+e^{-2q}}.
\end{equation}
Therefore, the band structure is $E_\pm(k) =\pm\sqrt{ h(k)^2+\Delta(k)^2}$, and the gap closes at 
\begin{equation}\label{eq:clean}
    \mu=\mu_\pm(V=0)=\pm\frac{2t}{1\mp e^{-p}}.
\end{equation} 
We define the topological invariant as the winding number of the vector $(h(k),\Delta(k))$ around the origin as $k$ varies over the Brillouin zone~\cite{pan2023majorana},
\begin{equation}\label{eq:nu}
    \mathcal{W}=\frac{1}{2\pi}\int_{-\pi}^{\pi}\partial_k\arg\cA_+(k)\,dk,
\end{equation}
where $\cA_\pm(k)=h(k)\pm\ii\Delta(k)$ are the Fourier transforms of $\cA_\pm$ in Eq.~\eqref{eq:chiral}.
Therefore, the topological regime with winding number $\mathcal{W}=1$ is $\mu_-(V=0)<\mu<\mu_+(V=0)$, and the trivial regime with $\mathcal{W}=0$ is $\mu<\mu_-(V=0)$ or $\mu>\mu_+(V=0)$ at $V=0$.

For $V> 0$, the quasiperiodic potential breaks translational invariance. 
On a finite chain, we estimate $\mathcal{W}$ from the net leftward flow of $U$ across the central bond~\cite{kitaev2006anyons,hamano2024flow}:
\begin{equation}\label{eq:real_nu}
    \widetilde{\mathcal{W}}=\sum_{i\in L,\,j\in R}\left(|U_{ij}|^2-|U_{ji}|^2\right),
\end{equation}
where $U$ is the unitary factor in the polar decomposition $\cA_+=U\sqrt{\cA_+^\dagger\cA_+}$.
{Here we take $L$ ($R$) as {the} $N/4$ sites immediately to the left (right) of the {central} bond. 
(The truncation inside the bulk region of the chain is necessary; otherwise the flow {is} manifestly zero, see Appendix~\ref{app:nu}.)
At $V=0$, $U(k)=\cA_+(k)/|\cA_+(k)|$, so $\widetilde{\mathcal{W}}$ reduces to the winding number in Eq.~\eqref{eq:nu} in the thermodynamic limit.}
Intuitively, the winding number counts the number of zero modes of $w_+$ at the left end minus that of $w_-$ at the same end, which takes {values in} $\left\{ -1,0,1 \right\}$. 
The $\mathcal{W}=1$ phase extends from $V=0$ to finite $V$. In the next section, we show that the quasiperiodic potential can induce a second topological phase with $\mathcal{W}=-1$.

\subsection{Localization}
\label{sec:duality}
We determine the localization transition from the zero-energy transfer matrix by numerically solving Eq.~\eqref{eq:zero}.
For $p=q$, the long-range sums in Eq.~\eqref{eq:zero} can be removed by a second-difference operation in a semi-infinite chain for both $w_+$ and $w_-$ as (see Appendix~\ref{app:duality})
\begin{equation}\label{eq:rec}
    a_{\pm,i+1}w_{\pm,i+1}+a_{\mp,i-1}w_{\pm,i-1}=b_i w_{\pm,i},
\end{equation}
for $i\ge2$, where $w_{\pm,i}$ is the component of $w_\pm$ at site $i$, and
\begin{equation}\label{eq:ab}
    a_{\pm,i}=\varepsilon_i-e^{p}(t\pm\Delta),~ b_i=2\cosh p\,\varepsilon_i-2t.
\end{equation}

We denote $\lambda_{\pm,1}\ge\lambda_{\pm,2}$ as the Lyapunov exponents of Eq.~\eqref{eq:rec} for $w_\pm$.
{Reflection maps the forward recursion for $w_-$ to the backward recursion for $w_+$ at phase $-\delta$. Inverting the transfer matrix product negates the exponents and reverses their order. Since the exponents are phase independent for almost every $\delta$, we have}
\begin{equation}\label{eq:pm}
    \lambda_{-,1}=-\lambda_{+,2},\qquad \lambda_{-,2}=-\lambda_{+,1}.
\end{equation}
Equation~\eqref{eq:rec} has two independent solutions, and the zero-energy equation at $i=1$ {[Eq.~\eqref{eq:boundary}]} selects one combination of them. 
\begin{enumerate}
    \item If $\lambda_{\pm,1}<0$, both solutions decay, and this combination is a left end mode in $w_\pm$.
    \item If $\lambda_{\pm,1}>0>\lambda_{\pm,2}$, only one solution decays. Equation~\eqref{eq:rec} fixes its ratio $w_{\pm,2}/w_{\pm,1}$, which equals the one required by Eq.~\eqref{eq:boundary} only with fine tuning, so the selected combination grows and there is no end mode in $w_\pm$.
    \item If $\lambda_{\pm,2}>0$, both solutions grow, and there is no end mode in $w_\pm$.
\end{enumerate}

{The chain is in} topological phase I if $\lambda_{+,1}<0$, {in} topological phase II if $\lambda_{-,1}<0$, and trivial if both are positive.
($\lambda_{\pm,1}$ cannot {both be} negative as $\lambda_{+,1}+\lambda_{-,1}=\lambda_{+,1}-\lambda_{+,2}\ge0$ due to Eq.~\eqref{eq:pm}.)
Since the hopping part of $\hat{h}$ (the pairing part $\hD$) is even (odd) under mirror reflection, and ergodicity makes the Lyapunov exponents independent of the quasiperiodic phase for almost every $\delta$, Eq.~\eqref{eq:zero} for $w_+$ maps into that for $w_-$ under mirror reflection with a shifted phase, and thus the partner $w_\mp$ of a left end mode in $w_\pm$ is its mirror image and decays away from the opposite end with the same exponent. (Namely, if $w_+$ is a left end mode, $w_-$ is a right end mode, and vice versa.)

\section{Topological phase diagram}
\label{sec:phase}
Using the Lyapunov exponents, we can map out the phase diagram in the $(\mu,V)$ plane for given $p,q$ and $\Delta$ from numerics. 
The two topological phases have an upper critical potential strength $\Vc$ that can be analytically bounded by a self-duality condition, and the other boundaries can be obtained by expanding around the zero potential limit. 
At $\Delta=t$, all phase boundaries {are} in closed form because {Eq.~\eqref{eq:zero} for $w_+$ gives a solvable first-order recursion}.
\subsection{Self-duality condition for the top phase boundaries}
\begin{figure*}[htbp]
\includegraphics[width=7in]{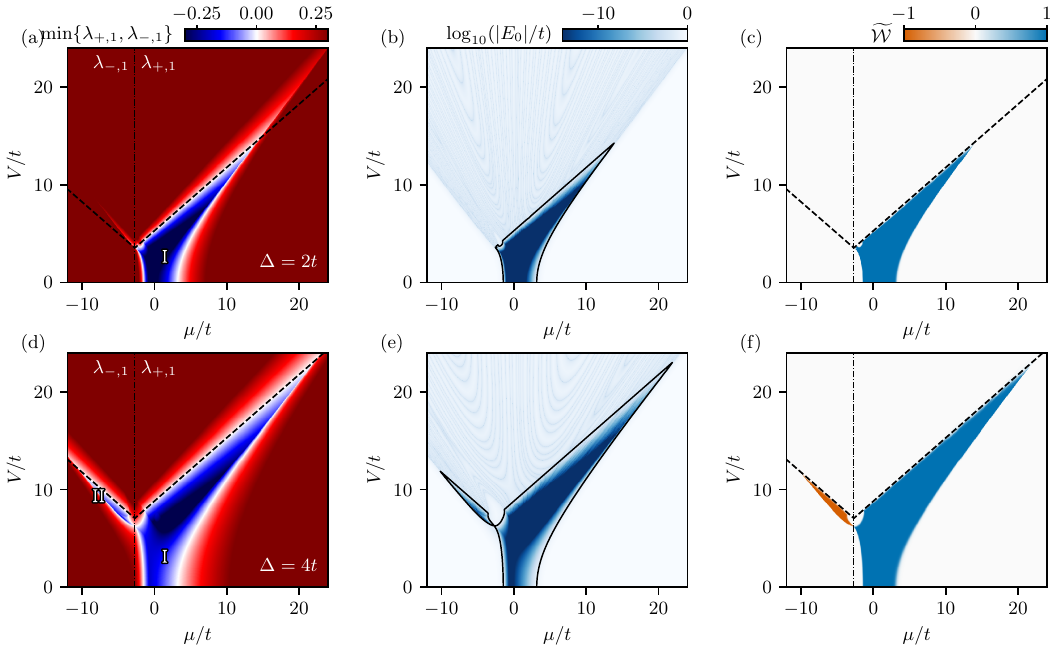}
\caption{Phase diagram for $p=q=1$ at (a)--(c) $\Delta=2t$ and (d)--(f) $\Delta=4t$.
(a,d) The smaller {of the two} larger Lyapunov exponents $\min\{\lambda_{+,1},\lambda_{-,1}\}$ over $20000$ sites at $\delta=0$; 
it is $\lambda_{+,1}$ ($\lambda_{-,1}$) to the right (left) of the black dash-dotted line $\mu=-te^{p}$.
The dashed line is the self-duality condition in Eq.~\eqref{eq:Vc}.
(b,e) Lowest BdG energy $|E_0|$ of an open chain with $N=200$ and $\delta=0$. 
The solid line is the contour $\min\{\lambda_{+,1},\lambda_{-,1}\}=0$.
(c,f) Real space winding number $\widetilde{\mathcal{W}}$ in Eq.~\eqref{eq:real_nu} for the same {open} chains.}
\label{fig:phase}
\end{figure*}

We first show {the} numerical phase diagram for a long-range coupling $p=q=1$ in Fig.~\ref{fig:phase} for two pairing strengths: $\Delta=2t$ on the top row where only topological phase I occurs, and $\Delta=4t$ on the bottom row where both topological phases appear.
In both cases, the sign of $\min\{\lambda_{+,1},\lambda_{-,1}\}$ in Fig.~\ref{fig:phase}(a,d) and the presence of an end mode of the open chain in Fig.~\ref{fig:phase}(b,e) coincide throughout the phase diagram {except near the phase boundaries} {(see Appendices~\ref{app:numerics-lyapunov} and~\ref{app:numerics-end-modes} for numerical details)}.
These two topological phases carry opposite winding numbers as shown in Fig.~\ref{fig:phase}(c,f).

{The} asymmetry between the two topological regimes comes from the finite pairing $\Delta$, which makes the coefficients $a_{+,i}$ and $a_{-,i}$ in Eq.~\eqref{eq:rec} unequal. 
Therefore, we compute the larger Lyapunov exponent $\lambda_{\pm,1}$ by combining Eqs.~\eqref{eq:rec} and~\eqref{eq:pm} as (see Appendix~\ref{app:avila}) 
\begin{equation}\label{eq:sum}
    \begin{split}
    &\E{\lambda_{+,1}-\lambda_{-,1}}=\E{\lambda_{+,1}+\lambda_{+,2}} \\
    &=\E{\log\abs{a_{-,i}/a_{+,i}}} = \kappa(c_-)-\kappa(c_+),
    \end{split}
\end{equation}
where \begin{equation}\label{eq:kappa}
    \begin{split}
        \kappa(c)&=\Theta(|c|-V)\arccosh(|c|/V),\\
        c_\pm&=\mu+e^p(t\pm\Delta),
    \end{split}
\end{equation} and $\Theta$ is the Heaviside step function, and $\E{\cdot}$ denotes the average over the phase $\delta$.
Therefore, $\lambda_{+,1}$ is the smaller of $\lambda_{\pm,1}$ when $\mu>-te^{p}$ where the topological phase I occurs, and $\lambda_{-,1}$ is the smaller when $\mu<-te^{p}$ where the topological phase II occurs, as shown in Fig.~\ref{fig:phase}(a,d).

However, Eq.~\eqref{eq:sum} itself does not determine the sign of the larger Lyapunov exponent. To further bound its sign, we apply the global theory of one-frequency cocycles~\cite{avila2015global,jitomirskaya2012analytic,avila2014complex,jitomirskaya2023onedimensional}
to the complexified recursion (see Appendix~\ref{app:bound}), which gives
\begin{equation}\label{eq:lam}
\lambda_{\pm,1}\ \ge\ \max\left\{p-\kappa(c_\pm),\ \frac{1}{2}(\kappa(c_\mp)-\kappa(c_\pm))\right\},
\end{equation}
with equality for $\kappa(c_+)>0$ and $\kappa(c_-)>0$ whenever the zero-energy cocycle is not uniformly hyperbolic.
In order to have a topological regime (i.e., $\lambda_{\pm,1}$ should be negative), the necessary condition is that both $p-\kappa(c_\pm)<0$ and $\kappa(c_\mp)-\kappa(c_\pm)<0$ hold. The latter is automatically satisfied by Eq.~\eqref{eq:sum}; therefore, we just need to consider the former, leading to the condition $V<\Vc$ with
\begin{equation}\label{eq:Vc}
    \Vc=\frac{|\mu+te^{p}|+e^{p}\Delta}{\cosh p}.
\end{equation}
We numerically find that this upper limit is actually relatively tight, serving as the top boundary (dashed lines) of the topological phases I and II as shown in Fig.~\ref{fig:phase}(a,d).
Near the topological transition in Eq.~\eqref{eq:Vc} but away from {the vertex at $\mu=-te^p$}, the {inverse} Majorana localization length is
\begin{equation}\label{eq:xi}
\xiM^{-1}=-\min\{\lambda_{+,1},\lambda_{-,1}\},
\end{equation}
which vanishes linearly at $\Vc$, leading to a correlation length critical exponent $\nu=1$.

\subsection{Left and right phase boundaries}
\begin{figure*}[htbp]
\includegraphics[width=7in]{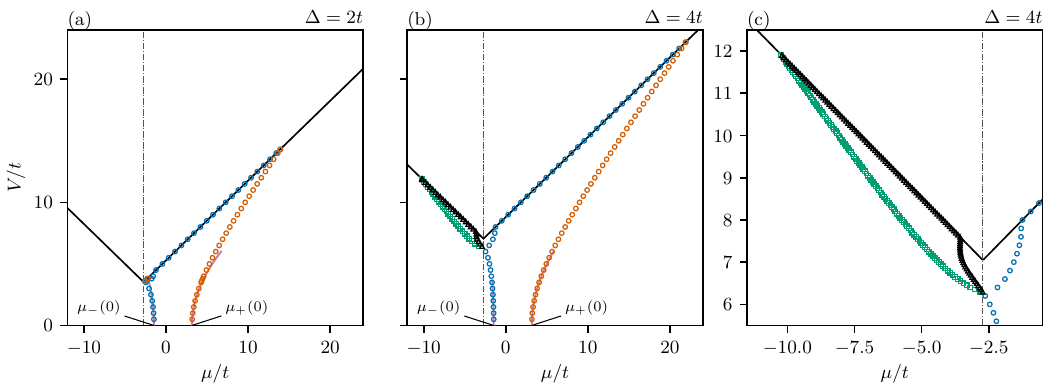}
\caption{
    Phase boundaries for $p=q=1$ at (a) $\Delta=2t$ and (b,c) $\Delta=4t$; (c) enlarges topological phase II. Blue and orange open circles show $\mu_-(V)$ and $\mu_+(V)$ of topological phase I, and green squares and black triangles show the left and right edges of topological phase II, numerically obtained from the zeros of $\lambda_{+,1}$ and $\lambda_{-,1}$ at $\delta=0$. The black line is Eq.~\eqref{eq:Vc}; solid pink curves show the small-$V$ expansions of Eq.~\eqref{eq:muu}. The dash-dotted line is $\mu=-te^{p}$. In (a,b), the short lines mark the clean boundaries $\mu_-(0)$ and $\mu_+(0)$ in Eq.~\eqref{eq:clean}.
}
\label{fig:bound}
\end{figure*}

In addition to the top boundary in the phase diagram for both topological regions, we also study the left and right boundaries of topological phases I and II as shown in Fig.~\ref{fig:bound}, where the open symbols show the numerical phase boundaries obtained from the zeros of $\lambda_{\pm,1}$, together with the analytic results. 
For topological phase I, as $V$ increases, the topological window $\mu_-(V)<\mu<\mu_+(V)$ first widens beyond the clean boundaries $\mu_-(0)$ and $\mu_+(0)$, then narrows and eventually closes. 
For small $V/t$, the phase boundaries are, to order $(V/t)^2$ (see Appendix~\ref{app:small}),
\begin{equation}\label{eq:muu}
\mu_\pm(V)\approx\mu_\pm(0)\pm\frac{V^2}{t}\,\frac{(\cosh p\mp\cos2\pi\alpha)[\mu_\pm(0)/t+e^{p}]}{Q(\mu_\pm(0))/t^2},
\end{equation}
with $Q(\mu)=a_+^2-2a_+a_-\cos(2\pi\alpha)+a_-^2$, where $a_\pm\equiv a_{\pm,i}(V=0)=-\mu-e^{p}(t\pm\Delta)$ are the site-independent values of $a_{\pm,i}$ in Eq.~\eqref{eq:ab}.
{We find that the small-$V$ expansions (pink curves) agree with the numerical phase boundaries at weak potential, with agreement extending to larger $V$ on the right branch.}

In contrast, topological phase II as shown in Fig.~\ref{fig:bound}(b,c) does not extend to $V=0$ and has two branches, which meet where the phase closes.
Its top branch follows the left arm of Eq.~\eqref{eq:Vc}, and its bottom branch is a gap closing, which we locate numerically from $\lambda_{-,1}=0$.
{For $p=q=1$ and $\Delta=4t$, we find numerically that topological phases I and II touch at a single point, $\mu=-te^p$ and $V\approx6.288t$.}
A direct transition between them changes the winding number by two, which requires both exponents to vanish.

\subsection{Inverse participation ratio}
\begin{figure*}[htbp]
\includegraphics[width=7in]{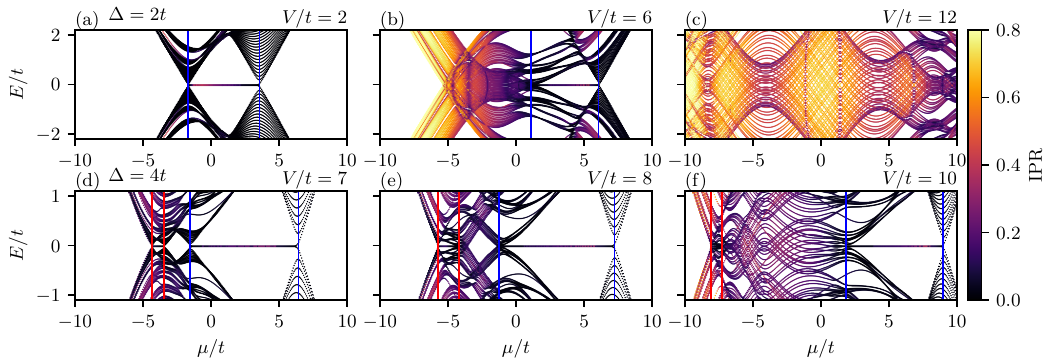}
\caption{{BdG spectra of open chains with $N=200$ as a function of $\mu$ for $p=q=1$, $\delta=0$.
{(a)--(c) $\Delta=2t$ with (a) $V=2t$, (b) $V=6t$, and (c) $V=12t$.
(d)--(f) $\Delta=4t$ with (d) $V=7t$, (e) $V=8t$, and (f) $V=10t$.}
Color indicates second-order $\text{IPR}_n^{(2)}$ in Eq.~\eqref{eq:ipr}. {Solid blue lines bound topological phase I ($\lambda_{+,1}=0$); solid red lines bound topological phase II ($\lambda_{-,1}=0$).}}}
\label{fig:spectra}
\end{figure*}

To study the localization transition, we compute the generalized Nambu inverse participation ratio (IPR) of order $\mathfrak{q}$ for a normalized BdG eigenstate with energy $E_n$ as
\begin{equation}\label{eq:ipr}
    \text{IPR}_n^{(\mathfrak{q})}=\sum_{i=1}^N\left(\abs{u_{n,i}}^{2\mathfrak{q}}+\abs{v_{n,i}}^{2\mathfrak{q}}\right),
\end{equation}
where $u_{n,i}$ and $v_{n,i}$ are the particle and hole amplitudes of level $n$ at site $i$. 
Figure~\ref{fig:spectra} shows the usual IPR at $\mathfrak{q}=2$.
The end modes of topological phase I lie at zero energy between the {blue lines} ($\lambda_{+,1}=0$).
In Fig.~\ref{fig:spectra}(d)--(f), the end modes of topological phase II form a shorter branch at the same energy between the {red lines} ($\lambda_{-,1}=0$).
For $p=q=1$ and $\Delta=4t$, the largest bulk gap we find in topological phase II is an order of magnitude smaller than the maximum in topological phase I.

\subsection{Exact solution for phase boundaries at $\Delta=t$}
\label{sec:dt}
Although the left and right phase boundaries generally require numerical evaluation of {$\lambda_{+,1}$}, there is a special case where all three boundaries of {topological phase I have} a closed form on the special line $\Delta=t$ such that {Eq.~\eqref{eq:zero} for $w_+$ yields a first-order recursion}.

The coefficient {$a_{-,i}$} in Eq.~\eqref{eq:ab} reduces to {$\varepsilon_i$}, and Eq.~\eqref{eq:zero} {for $w_+$} gives the first-order recursion {$w_{+,i+1}/w_{+,i}=-e^{p}\varepsilon_i/(2te^{p}-\varepsilon_{i+1})$}, leading to a phase-averaged Lyapunov exponent of (see Appendix~\ref{app:dt})
\begin{equation}\label{eq:dt}
\tilde\lambda_+=\E{\log\abs{w_{+,i+1}/w_{+,i}}}=p+\kappa(\mu)-\kappa(\mu+2te^{p}),
\end{equation}
with $\kappa$ defined in Eq.~\eqref{eq:kappa}. 
The larger exponent of Eq.~\eqref{eq:rec} is $\lambda_{+,1}=\max\{-p,\tilde\lambda_+\}$ (Appendix~\ref{app:dt}).

For $\abs{\mu}\le V$, we have $\kappa(\mu)=0$ and setting $\tilde\lambda_+=0$ in Eq.~\eqref{eq:dt} gives the top boundary in Eq.~\eqref{eq:Vc} with $\Delta=t$.
For $\abs{\mu}> V$, the same condition gives the right and left branches, respectively:
\begin{equation}\label{eq:dtbound}
\mu_\pm(V)=-te^{p}+\sqrt{\frac{2t^2e^{2p}(\cosh p\pm1)\pm V^2\sinh^2p}{2(\cosh p\mp1)}}.
\end{equation}
The right and left {branches meet} the top boundary at {$\mu_\pm(V_\pm)=\pm V_\pm$}, respectively, where $V_\pm=2te^{p}/(\cosh p\mp1)$.

However, the topological phase II is absent on this line: for $w_-$, Eq.~\eqref{eq:zero} at $\Delta=t$ is 
\begin{equation}
    \varepsilon_iw_{-,i}+2t\sum_{j<i}e^{-p(i-j-1)}w_{-,j}=0,
\end{equation} 
which gives $w_{-,i}=0$ site by site from $i=1$.

\begin{figure}[htbp]
\includegraphics[width=3.4in]{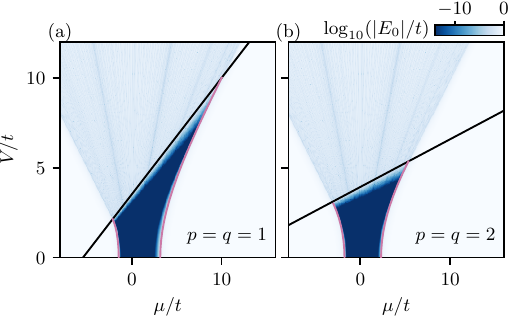}
\caption{Lowest BdG energy $|E_0|$ of open chains with $N=200$, {$\delta=0$}, in the $(\mu,V)$ plane for the exact solution limit $\Delta=t$ at {(a) $p=q=1$ and (b) $p=q=2$}. The black solid line is the top boundary, Eq.~\eqref{eq:Vc}. Solid pink curves show the right and left branches $\mu_+(V)$ and $\mu_-(V)$ of Eq.~\eqref{eq:dtbound}.}
\label{fig:dt}
\end{figure}

Figure~\ref{fig:dt} compares these results with the numerical end-mode energy of open chains for $p=1,2$; the closed forms agree with the numerics to the resolution of the figure. 

\section{Dependence on the ranges of hopping and pairing}
\label{sec:range}
With the understanding of long-range hopping and pairing, we now turn to the effect of the hopping and pairing ranges on the two topological phases.

\subsection{Topological phase I}
\begin{figure*}[htbp]
\includegraphics[width=7in]{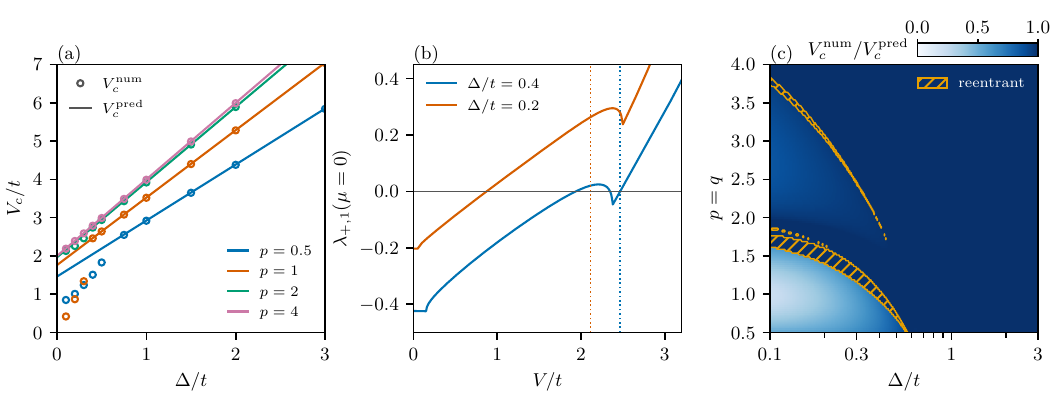}
\caption{
    (a) Upper critical potential of topological phase I at $\mu=0$ for $p=q=0.5,1,2,4$. Open circles show $\Vc^{\mathrm{num}}$, obtained from the last negative-to-positive crossing of {$\lambda_{+,1}$} as $V$ increases; solid lines show the self-duality prediction $\Vc^{\mathrm{pred}}$ from Eq.~\eqref{eq:Vc} at $\mu=0$. 
    (b) Larger Lyapunov exponent {$\lambda_{+,1}$} at $\mu=0$ for $p=q=1$ and $\Delta=0.4t$ and $0.2t$; dotted lines mark the critical potentials predicted by Eq.~\eqref{eq:Vc} at $\mu=0$. (c) Ratio $\Vc^{\mathrm{num}}/\Vc^{\mathrm{pred}}$ at $\mu=0$, in the $(\Delta,p)$ plane. Unity indicates agreement ($\Vc^{\mathrm{num}}=\Vc^{\mathrm{pred}}$); lower values indicate that the prediction overestimates the upper critical potential. Orange hatching marks reentrance at lower $V$.}
\label{fig:pdelta}
\end{figure*}

We first examine how the {pairing strength and the} hopping and pairing ranges affect the topological {phases}.
{At $\mu=0>-te^{p}$, only topological phase I can occur.}
For fixed $p=q$ and $\Delta$, we denote by $\Vc$ the upper critical potential at $\mu=0$, beyond which the system remains topologically trivial. Its numerical estimate $\Vc^{\mathrm{num}}$ is obtained from the last negative-to-positive crossing of {$\lambda_{+,1}$} as $V$ increases.
The self-duality prediction $\Vc^{\mathrm{pred}}$ from Eq.~\eqref{eq:Vc} at $\mu=0$ increases linearly with $\Delta$ at the rate $2/(1+e^{-2p})$.
Figure~\ref{fig:pdelta}(a) shows that $\Vc^{\mathrm{pred}}$ agrees with $\Vc^{\mathrm{num}}$ except at small $\Delta$, where it overestimates the upper critical potential.
The affected range is $\Delta\lesssim0.5t$ for $p\le1$ and shrinks for larger $p$.
When the numerical upper critical potential lies below the prediction (i.e., $\Vc^{\mathrm{num}}<\Vc^{\mathrm{pred}}$), the determinant-normalized zero-energy cocycle is uniformly hyperbolic at the transition, and the inequality~\eqref{eq:lam} is strict.
Figure~\ref{fig:pdelta}(b) shows two examples at $p=1$ and $\mu=0$: for $\Delta=0.4t$, the system leaves and reenters the topological phase as $V$ increases, before becoming trivial at the predicted potential; for $\Delta=0.2t$, it becomes trivial below the prediction without reentrance.

The early loss of topological phase I at {$p=1$ and} $\Delta=0.2t$ can be understood from Bragg scattering {between states near the normal-state Fermi momenta $\pm k_F$}.
The quasiperiodic potential can open a gap {near the Fermi energy} even without pairing. {For these parameters, the two-state approximation predicts that the superconducting gap closes when the potential matrix element $V/2$ approximately equals the pairing amplitude $\abs{\Delta(k_F)}\approx0.43t$.}
The hopping range sets the clean Fermi momentum at $\mu=0$ through $\cos k_F=e^{-p}$.
For the short-range coupling $p\gg 1$, {the Fermi momenta are near $\pm\pi/2$, so their separation $2k_F\approx\pi$ does not match the momentum transfer $\pm2\pi\alpha$ of the quasiperiodic potential modulo $2\pi$.}
For the long-range coupling $p=1$ in Fig.~\ref{fig:pdelta}(b), the potential {couples states with momenta near $\pm k_F$}, where {$k_F=\arccos(e^{-1})\approx\pi(1-\alpha)\approx0.38\pi$}.
Keeping only the two coupled momenta gives a gap-closing estimate {of} $V\approx0.86t$, close to the numerical {transition at} $0.87t$ in Fig.~\ref{fig:pdelta}(b) (Appendix~\ref{app:scattering}).

{Even when the quasiperiodic potential does not connect the two Fermi points exactly, Bragg scattering can still close the superconducting gap if the potential is strong enough (or the pairing $\Delta$ is weak enough).}
We numerically compute the deviation $\Vc^{\mathrm{num}}/\Vc^{\mathrm{pred}}$ in Fig.~\ref{fig:pdelta}(c) as a function of $\Delta$ and $p=q$, and find significant deviations for small $\Delta$ and small $p$.

\begin{figure}[htbp]
\centering
\includegraphics[width=3.4in]{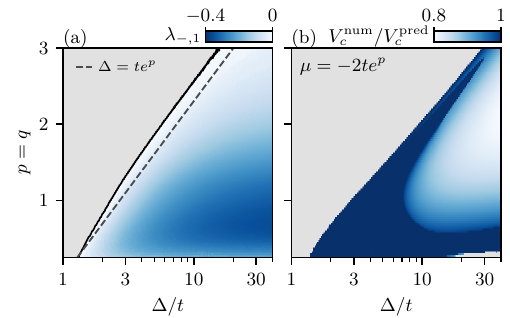}
\caption{
    {Topological phase II at $p=q$. (a) Minimum of $\lambda_{-,1}$ over the sampled $(\mu,V)$ plane. {Gray denotes the trivial phase.} The solid line marks the onset $\Delta_c(p)$; the dashed line $\Delta=te^p$ is a guide.
    (b) Upper critical potential of topological phase II on the cut $\mu=-2te^p$, divided by the prediction from Eq.~\eqref{eq:Vc}. We locate $\Vc^{\mathrm{num}}$ at the last negative-to-positive crossing of $\lambda_{-,1}$ as $V$ increases. Gray denotes the trivial phase throughout the $V$ scan on this cut.}}
\label{fig:phaseIIrange}
\end{figure}

\subsection{Topological phase II}
For topological phase II, we find that it does not always exist, and therefore, we numerically compute the minimum of $\lambda_{-,1}$ for a given $(\Delta,p)$ over the sampled $(\mu,V)$ plane, as shown in Fig.~\ref{fig:phaseIIrange}(a).
We find a threshold $\Delta_c(p)$ beyond which topological phase II exists.
This threshold (solid line in Fig.~\ref{fig:phaseIIrange}(a)) increases with $p$ approximately as $te^{p}$ (dashed line in Fig.~\ref{fig:phaseIIrange}(a)) with $\Delta_c\approx2.3t$ for $p=1$.
In the nearest-neighbor limit $p=q\to\infty$, Eq.~\eqref{eq:sum} becomes $\lambda_{+,1}-\lambda_{-,1}=\log|(t-\Delta)/(t+\Delta)|<0$ for all $\mu$, and {topological phase II} is absent for any $\Delta$.
Therefore, the existence of {topological phase II} is an interplay between the long-range coupling, the strong pairing $\Delta$, and finite quasiperiodic potential $V$.

To compare the upper critical potentials of the two phases, we choose $\mu=-2te^p$ for topological phase II, which is a symmetric line cut about the line $\mu=-te^p$ through the vertex separating the two topological phases in Fig.~\ref{fig:bound}(b).
Therefore, the predicted upper critical potential shares the same {value} 
\begin{equation}
    \Vc^{\mathrm{pred}}=\frac{e^p(t+\Delta)}{\cosh p},
\end{equation}
as in Eq.~\eqref{eq:Vc}. 
Figure~\ref{fig:phaseIIrange}(b) gives $\Vc^{\mathrm{num}}/\Vc^{\mathrm{pred}}$ between approximately $0.80$ and $1$ on the sampled grid.
{Although topological phase II requires stronger pairing, the deviation from the predicted upper critical potential grows with $\Delta$ in this phase, opposite to the trend in topological phase I.}

\subsection{Varying the hopping and pairing ranges independently}
\begin{figure*}[htbp]
\includegraphics[width=7in]{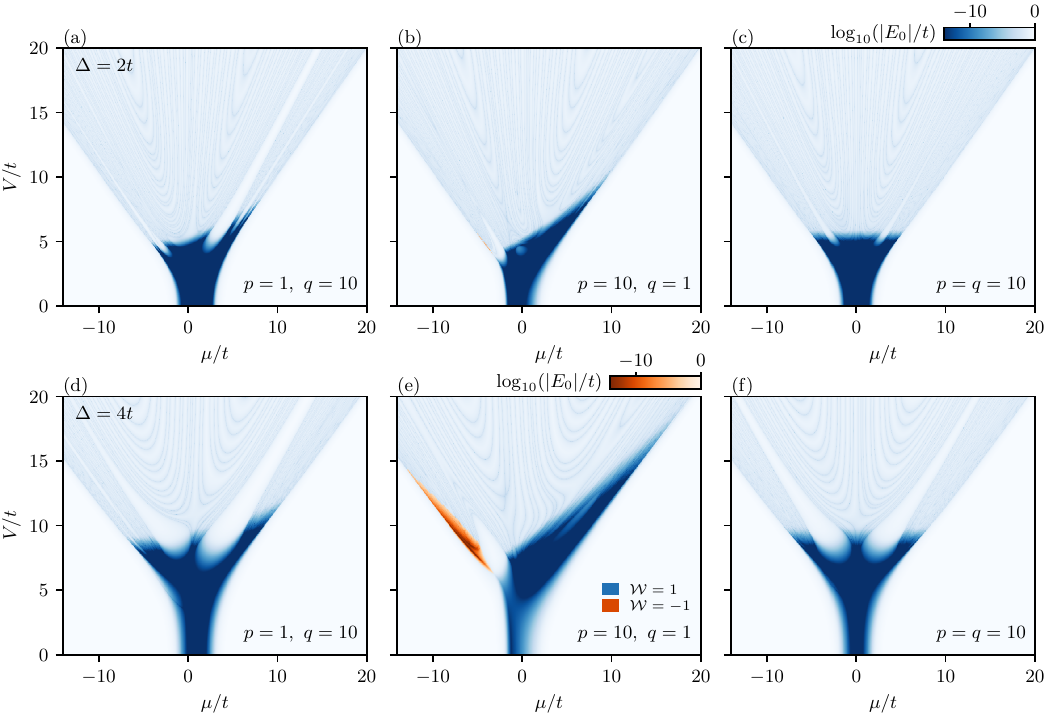}
\caption{Lowest BdG energy $|E_0|$ of open chains with $N=200$, $\delta=0$, in the $(\mu,V)$ plane {at (a)--(c) $\Delta=2t$ and (d)--(f) $\Delta=4t$, with (a,d) $(p,q)=(1,10)$, (b,e) $(p,q)=(10,1)$, and (c,f) $(p,q)=(10,10)$}.
{In (e), the two topological phases have winding numbers $\mathcal{W}=1$ (blue) and $\mathcal{W}=-1$ (orange). The blue scale also covers the trivial region.}
}
\label{fig:pq}
\end{figure*}

Finally, we consider the case where the hopping and pairing ranges are different, i.e., $p\ne q$.
Here, no duality that removes both long-range sums is available, and we determine the phase diagram numerically from the lowest BdG energy of open chains. 
Figure~\ref{fig:pq} shows the $(\mu,V)$ plane for $(p,q)=(1,10)$, $(10,1)$, and $(10,10)$ {at $\Delta=2t$ [Fig.~\ref{fig:pq}(a)--(c)] and $\Delta=4t$ [Fig.~\ref{fig:pq}(d)--(f)], in contrast to the $p=q=1$ case shown in Fig.~\ref{fig:phase}(b,e).}
We first consider the smaller {superconducting} pairing at $\Delta=2t$. In all three cases, the region with an end mode narrows as $V$ increases and closes at a finite $V$, where only topological phase I occurs.
{Compared with $p=q=1$, the topological window closes at a smaller $V$ when either the hopping or the pairing range is shortened.}
{For $p=q=10$ and $\mu=0$, we find $\Vc\approx6t$ from the zero of $\lambda_{+,1}$ computed over $80000$ sites, in agreement with the nearest-neighbor result $\Vc=2(t+\Delta)$}~\cite{degottardi2013majoranaa,cai2013topological}.

For larger {superconducting} pairing at $\Delta=4t$, a short range of {pairing} does not change the qualitative behavior compared to the smaller pairing, as shown in Fig.~\ref{fig:pq}(d,f).
{However, with long-range pairing, topological phase II persists at negative $\mu$ even for short-range hopping, as shown by the orange strip in Fig.~\ref{fig:pq}(e) with an opposite winding number.}

\section{Localization transition}\label{sec:localization}
Finally, we study the localization transition between the extended and localized states based on the IPR in Fig.~\ref{fig:spectra}, where localized states have a finite IPR and the extended states have a vanishing IPR at $N=200$.
Inside the extended states, we can further distinguish between ergodic extended states and multifractal extended states by the scaling of the IPR with system size $N$~\cite{wegner1980inverse,evers2008anderson}, i.e., 
\begin{equation}\label{eq:ipr_N}
    \text{IPR}_n^{(\mathfrak{q})}\sim N^{-D_{\mathfrak{q}}(\mathfrak{q}-1)}.
\end{equation}
For the localized state where the wave function is at specific sites, $\text{IPR}_n^{(\mathfrak{q})}$  approaches a constant finite value independent of $N$, leading to a vanishing $D_{\mathfrak{q}}\sim0$;
for the ergodic extended state where the wave function is delocalized and every site is almost equally occupied as $1/N$, the $\text{IPR}_n^{(\mathfrak{q})}$ scales as $1/N^{\mathfrak{q}-1}$, leading to $D_{\mathfrak{q}}\sim1$.
In between, we have extended states whose wave functions are self-similar, manifesting a fractal dimension with $0<D_{\mathfrak{q}}<1$. Furthermore, if $D_{\mathfrak{q}}$ depends on $\mathfrak{q}$, the extended states are multifractal.
Therefore, the fractal dimension $D_{\mathfrak{q}}$ serves as a better indicator of the localization transition than the IPR itself.

\subsection{Energy-resolved fractal dimension $D_{\mathfrak{q}}(E)$}
\begin{figure*}[htbp]
{\includegraphics[width=7in]{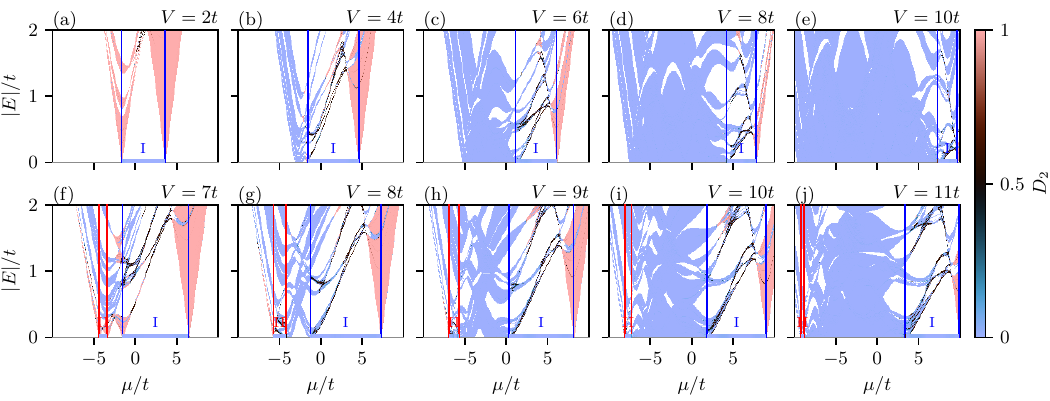}}
\caption{Energy-resolved second-order fractal dimension $D_2$ in Eq.~\eqref{eq:Dq} of the bulk states with positive energies at $p=q=1$ for $\Delta=2t$ (top row) and $\Delta=4t$ (bottom row). (a)--(e) $V/t=2,4,6,8,10$; (f)--(j) $V/t=7,8,9,10,11$. The fitting of $D_2$ is from $N=800$ to $N=3200$ with $\delta E = 0.01t$, and averaged over 12 evenly spaced $\delta$ values.  
Solid vertical lines mark the left and right edges of {topological phase I} (blue) and {topological phase II} (red).}
\label{fig:bulk}
\end{figure*}

We start with the second-order fractal dimension $D_2$ corresponding to the usual IPR.
Here, the original scaling of the $\text{IPR}_n^{(2)}$ in Eq.~\eqref{eq:ipr_N} at a fixed energy level index $n$ is not meaningfully defined for a fitting across different system sizes $N$ because the energy $E_n$ can shift as $N$ changes.
Therefore, we instead define an energy-resolved IPR averaged over a small energy window $I(E;\delta E)=(E-\frac{\delta E}{2}, E+\frac{\delta E}{2})$, and compute its scaling with the system size $N$ to {obtain} the energy-resolved fractal dimension $D_{\mathfrak{q}}(E)$ defined in Eq.~\eqref{eq:Dq} in Appendix~\ref{app:Dq}.

We present the line cut of the energy-resolved second-order fractal dimension $D_2(E)$ as shown in Fig.~\ref{fig:bulk} along the line cut of a fixed $V$ for $\Delta=2t$ (top row) and $\Delta=4t$ (bottom row).
For the zero-energy states, the $D_2$ is manifestly zero as expected for a localized Majorana edge state. 
For the low-energy bulk spectrum, $D_2$ changes from 1 to 0 as $V$ increases, indicating a transition from ergodic extended to localized states. 
However, the transition is not monotonic in energy. 
For example, at $\mu=4.2t$ in Fig.~\ref{fig:bulk}(c), the windows starting at $\abs{E}/t=1.18$, $1.74$, and $1.91$ give $D_2$ close to zero, one, and zero, respectively. A single straight mobility edge in the $(\mu,\abs{E})$ plane cannot separate these states.

Besides the ergodic extended and localized states with $D_2\approx1$ and $0$, we also notice that there are finite-energy states with intermediate $D_2$ in both topological phases I and II, indicated by the dark color in Fig.~\ref{fig:bulk}(b)--(j). 
{For example, in topological phase II, the window starting at $\abs{E}/t=0.10$ gives $D_2\approx0.52$ at $\mu=-5.5t$ in Fig.~\ref{fig:bulk}(g) and $D_2\approx0.51$ at $\mu=-6.6t$ in Fig.~\ref{fig:bulk}(h).}
This implies a possible multifractal behavior of the bulk states in both topological phases.
However, the fact that $D_2$ {lies} between 0 and 1 itself does not guarantee multifractality; therefore, we further compute the fractal dimension $D_{\mathfrak{q}}$ for different moment orders $\mathfrak{q}$ to confirm the multifractal behavior of the bulk states as shown in Fig.~\ref{fig:bulk-dq}.

\subsection{Multifractality in topological phases}

\begin{figure*}[htbp]
{\includegraphics[width=7in]{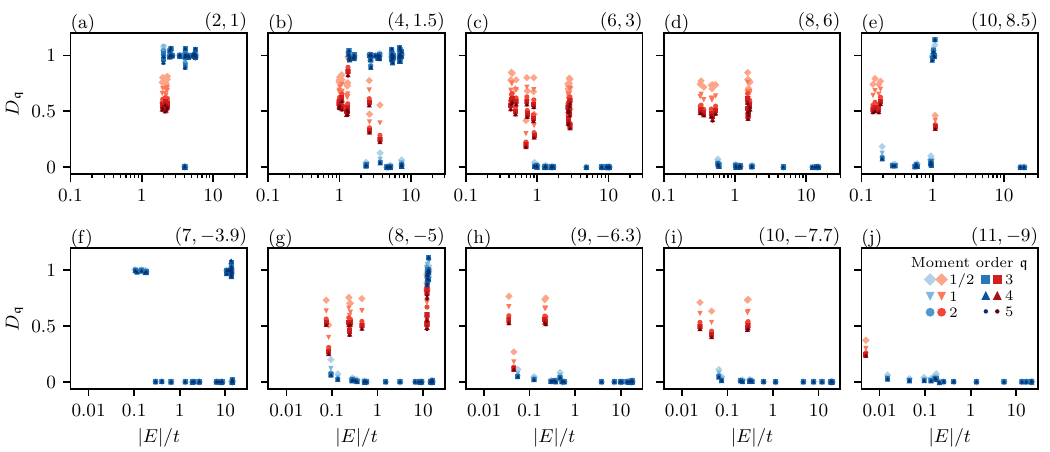}}
\caption{{Fractal dimension $D_{\mathfrak{q}}$ of the bulk states versus $\abs{E}/t$ for $\mathfrak{q}=1/2,1,2,3,4,5$ at a fixed $(V/t,\mu/t)$ implied by the panel title. 
(a)--(e) are in {topological phase I} at $\Delta=2t$ and (f)--(j) in {topological phase II} at $\Delta=4t$. 
Red denotes windows with $0.1<D_2<0.9$ and blue denotes the remaining windows; darker shades indicate larger $\mathfrak{q}$.}}
\label{fig:bulk-dq}
\end{figure*}

Figure~\ref{fig:bulk-dq} compares the six moment orders at fixed $V$ and $\mu$. 
As the moment order $\mathfrak{q}$ increases from $1/2$ to $5$, the fractal dimension $D_{\mathfrak{q}}$ does not change for the ergodic extended states and the localized states (blue markers), but it manifests a clear decreasing trend for the intermediate states (red markers). 
This dependence on $\mathfrak{q}$ supports multifractal scaling of finite-energy bulk states in both topological phases over the sizes studied.

\subsection{Fraction of each phase}
Therefore, we can operationally define the multifractality of the bulk states by looking at $D_2$ itself with $0.1<D_2<0.9$, the ergodic extended for $D_2\geq0.9$, and the localized for $D_2\leq0.1$.
We then ask what fraction of the bulk states in the full positive-energy spectrum are multifractal, ergodic extended, or localized.
We define $\mathcal{N}_{x,N}(E)$ as the {integrated} density of states {of} class $x$ up to energy $E$, where {$x\in\{\text{multifractal},\text{ergodic},\text{localized}\}$}. The full-spectrum fraction is
\begin{equation}\label{eq:bulk-fraction}
    {f_x(V,\mu)=\lim_{N\to\infty}\frac{\mathcal{N}_{x,N}(+\infty)}{{\sum_{x'}\mathcal{N}_{x',N}(+\infty)}}.}
\end{equation}

\begin{figure*}[htbp]
{\includegraphics[width=7in]{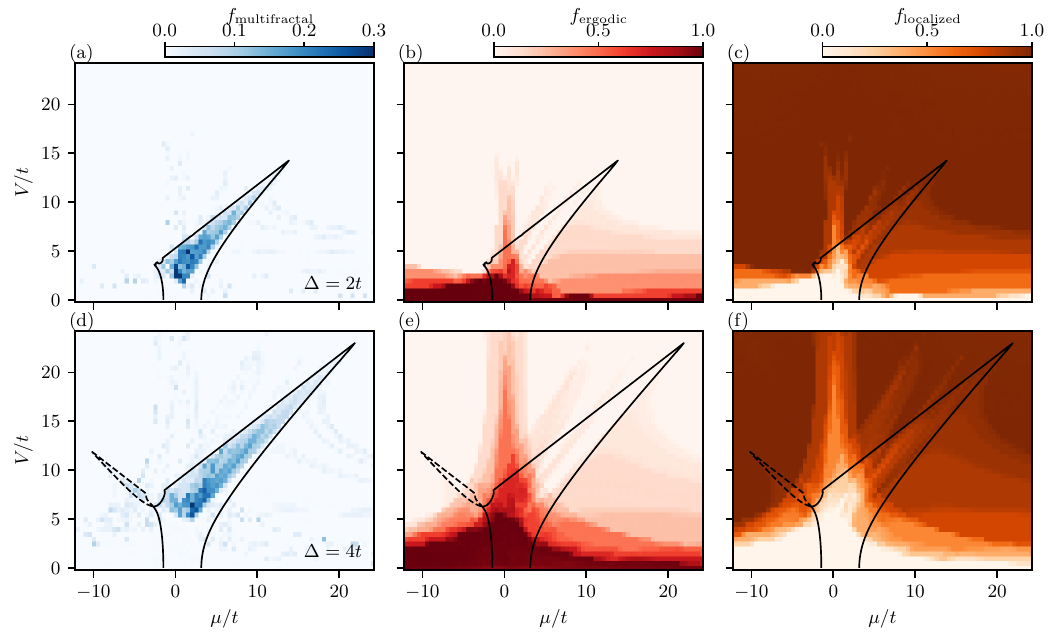}}
\caption{{Fractions of the bulk spectrum in the $(\mu,V)$ plane for $p=q=1$ at (a)--(c) $\Delta=2t$ and (d)--(f) $\Delta=4t$.
{The columns show (a,d) the fraction of multifractal states $f_{\text{multifractal}}$ ($0.1<D_2<0.9$), (b,e) ergodic states $f_{\text{ergodic}}$ ($D_2\geq0.9$), and (c,f) localized states $f_{\text{localized}}$ ($D_2\leq0.1$).}
Solid and dashed curves mark topological phase I and topological phase II, respectively.}}
\label{fig:bulk-fractions}
\end{figure*}

Figure~\ref{fig:bulk-fractions} shows the fractions estimated. Most bulk states are ergodic extended at weak potential and localized at strong potential, while {a} significant fraction of the bulk states are multifractal inside the topological phase.

\section{Conclusion}
\label{sec:conclusion}

In this work, we show that a Kitaev chain with exponentially decaying hopping and pairing in a quasiperiodic potential has two topological phases with opposite winding numbers.
For $p=q$, the self-duality gives one zero-energy Lyapunov exponent for each phase, and the chain loses its Majorana end modes when this exponent vanishes.
{Topological phase I contains the clean topological superconductor continued from the pristine Kitaev chain, while topological phase II exists only at finite potential strength and requires strong long-range pairing.}

The upper boundary of each phase closely follows the self-duality line.
Along the remaining boundaries, the bulk gap closes and reopens. For topological phase I, these gap closings start at the clean band edges, and their locations can be obtained exactly at $\Delta=t$. 
For weak pairing, scattering between states near $+k_F$ and $-k_F$ can destroy topological phase I below the self-duality threshold. For $p\ne q$, Majorana end modes persist, but shortening either the hopping or the pairing range lowers {the potential strength at which topological phase I disappears} over the ranges studied.

In both topological phases, localized Majorana end modes coexist with finite-energy bulk states whose fractal dimension $D_{\mathfrak{q}}$ decreases with moment order $\mathfrak{q}$ over the sizes studied. Most bulk states are ergodic extended at weak potential and localized at strong potential. At intermediate strength, localized and extended states can alternate with energy at fixed chemical potential, so a single straight mobility edge cannot separate them.

\begin{acknowledgments}
We are grateful for support from the Laboratory for Physical Sciences. 
H.P. is supported by startup funds at the University of Florida.
The authors are responsible for the work and acknowledge AI assistance from Claude Fable 5.1 and OpenAI GPT 6 Astra for help with calculations, figures, and writing.
The authors acknowledge UFIT Research Computing for providing computation resources and support that have contributed to the research results reported in this publication.
\end{acknowledgments}

\appendix

\section{Real space winding number}
\label{app:nu}

At $V=0$, the chiral block $\cA_+$ in Eq.~\eqref{eq:chiral} acts on a bulk plane wave {$e^{\ii ki}$} as multiplication by $\cA_+(k)=h(k)+\ii\Delta(k)$. The positive factor in the polar decomposition $\cA_+=U\sqrt{\cA_+^\dagger\cA_+}$ therefore has eigenvalue $\sqrt{\cA_+(k)^*\cA_+(k)}=|\cA_+(k)|$. In a gapped bulk this magnitude is nonzero, so
\begin{equation}
    U(k)=\frac{\cA_+(k)}{|\cA_+(k)|}=e^{\ii\phi(k)}.
\end{equation}
Following $\phi(k)$ continuously across the Brillouin zone gives $\mathcal{W}=[\phi(\pi)-\phi(-\pi)]/(2\pi)$ in Eq.~\eqref{eq:nu}.

To express this winding in real space, we denote {$U_r=U_{i,i+r}$}, independent of {$i$} in the clean bulk. With the same plane-wave convention, $U(k)=\sum_{r\in\mathbb Z}U_r e^{\ii kr}$. Since $U(k)^*\partial_k U(k)=\ii\partial_k\phi(k)$, Fourier orthogonality gives
\begin{equation}\label{eq:winding_displacement}
    \mathcal{W}=\frac{1}{2\pi\ii}\int_{-\pi}^{\pi} U(k)^*\partial_k U(k)\,dk
    =\sum_{r\in\mathbb Z}r|U_r|^2.
\end{equation}
For $r>0$, the link between sites {$i$} and {$i+r$} crosses the cut between $m$ and $m+1$ when {$i\le m<i+r$}. 
For each of the $r$ such links, the leftward flow ({$i+r\to i$}) has weight {$|U_{i,i+r}|^2=|U_r|^2$} and the rightward flow ({$i\to i+r$}) has weight {$|U_{i+r,i}|^2=|U_{-r}|^2$}.
The net leftward flow summed over all separations is thus $\sum_{r>0}r(|U_r|^2-|U_{-r}|^2)$, which is Eq.~\eqref{eq:winding_displacement}.

The flow across a bond can be generalized even without translation symmetry ($V>0$) as defined in Refs.~\cite{kitaev2006anyons,hamano2024flow}. 
Here, $L$ and $R$ can occupy an entire semi-infinite chain in the infinite chain. 
However, in the finite chain, we truncate the partition in the bulk.
Otherwise, if $L$ and $R$ partition an entire finite chain, summing the unit row and column norms of $U$ over $L$ gives
\begin{equation}
    \sum_{i\in L,\,j\in R}|U_{ij}|^2=|L|-\sum_{i,j\in L}|U_{ij}|^2=\sum_{i\in L,\,j\in R}|U_{ji}|^2,
\end{equation}
where $|L|$ is the number of sites in $L$. The net flow then manifestly vanishes. This is also expected from the finite-size effect as all finite-size systems are, strictly speaking, topologically trivial. What matters is the behavior in the thermodynamic limit.

\section{Zero-energy recursion for $p=q$}
\label{app:duality}

For $p=q$, Eq.~\eqref{eq:zero} at site $i$ of the semi-infinite chain reads
\begin{equation}\label{eq:A1}
(\cA_\pm w_\pm)_i=\varepsilon_iw_{\pm,i}+(t\pm\Delta)\rho_{\pm,i}+(t\mp\Delta)\ell_{\pm,i}=0,
\end{equation}
where $\rho_{\pm,i}=\sum_{j>i}e^{-p(j-i-1)}w_{\pm,j}$ and $\ell_{\pm,i}=\sum_{j<i}e^{-p(i-j-1)}w_{\pm,j}$. Separating the nearest site from each sum gives
$\rho_{\pm,i}-e^{-p}\rho_{\pm,i+1}=w_{\pm,i+1}$ and $\ell_{\pm,i+1}-e^{-p}\ell_{\pm,i}=w_{\pm,i}$.
For $i\ge2$, the difference $D_{\pm,i}=(\cA_\pm w_\pm)_i-e^{-p}(\cA_\pm w_\pm)_{i-1}$ cancels the left tail, leaving $(t\pm\Delta)(1-e^{-2p})\rho_{\pm,i}$ as the only sum.
The second difference $D_{\pm,i+1}-e^pD_{\pm,i}=(\cA_\pm w_\pm)_{i+1}-2\cosh p\,(\cA_\pm w_\pm)_i+(\cA_\pm w_\pm)_{i-1}$ cancels the right tail and gives
\begin{equation}\label{eq:recursion}
\begin{split}
    &[\varepsilon_{i+1}-e^p(t\pm\Delta)]w_{\pm,i+1}+[\varepsilon_{i-1}-e^p(t\mp\Delta)]w_{\pm,i-1}\\
    &\quad-(2\cosh p\,\varepsilon_i-2t)w_{\pm,i}=0,
\end{split}
\end{equation}
i.e.,  Eq.~\eqref{eq:rec}.
The recursion determines $w_{\pm,i}$ for $i\ge3$ from $w_{\pm,1}$ and $w_{\pm,2}$.
At $i=1$, Eq.~\eqref{eq:A1} gives $\varepsilon_1w_{\pm,1}+(t\pm\Delta)\rho_{\pm,1}=0$. The difference $(\cA_\pm w_\pm)_2-e^p(\cA_\pm w_\pm)_1$ cancels the right tail and gives the boundary condition
\begin{equation}\label{eq:boundary}
    [\varepsilon_2-e^p(t\pm\Delta)]w_{\pm,2}+[(t\mp\Delta)-\varepsilon_1e^p]w_{\pm,1}=0,
\end{equation}
which restricts the ratio $w_{\pm,2}/w_{\pm,1}$ of the first two sites.

\section{Sum of the Lyapunov exponents}
\label{app:avila}

We consider the recursion for $w_+$. {The $w_-$ recursion follows from the $w_+$ recursion by $\Delta\to-\Delta$, so exchanging $c_+$ and $c_-$ gives the bound for $\lambda_{-,1}$ in Eq.~\eqref{eq:lam}.}
The transfer matrix of Eq.~\eqref{eq:rec} is 
\begin{equation}
    M_i=(a_{+,i+1})^{-1}\begin{pmatrix}b_i&-a_{-,i-1}\\a_{+,i+1}&0\end{pmatrix}.
\end{equation}
Therefore, the sum of the phase-averaged Lyapunov exponents is:
\begin{equation}
    \E{\lambda_{+,1}+\lambda_{+,2}}=\lim_{N\to\infty}\frac{1}{N-2}\sum_{i=2}^{N-1}\E{\log\abs{\det M_i}}.
\end{equation}
With the uniform measure on the phase, we obtain
\begin{equation}\label{eq:average}
    \E{\log|\det M_i|}=\int_0^{2\pi}\frac{d\theta}{2\pi}
    \log\left|\frac{V\cos\theta-c_-}{V\cos\theta-c_+}\right|,
\end{equation}
where $c_\pm=\mu+e^p(t\pm\Delta)$. 
Jensen's formula gives
\begin{equation}\label{eq:phase-average}
    \int_0^{2\pi}\frac{d\theta}{2\pi}\log|V\cos\theta-c|=\log\frac V2+\kappa(c),
\end{equation}
where $\kappa(c) = \Theta(|c|-V)\arccosh(|c|/V)$.
Therefore, the $\log\frac{V}{2}$ terms cancel in Eq.~\eqref{eq:average}, and we obtain
\begin{equation}
    \lambda_{+,1}+\lambda_{+,2}=\kappa(c_-)-\kappa(c_+).
\end{equation}
Since $\alpha$ is irrational, the phase rotation is ergodic, so this sum equals its phase average for almost every $\delta$.
Substituting $\lambda_{+,2}=-\lambda_{-,1}$ from Eq.~\eqref{eq:pm} gives the sum rule in Eq.~\eqref{eq:sum}.

\section{Lower bound of the larger Lyapunov exponent $\lambda_{\pm,1}$}\label{app:bound}

To bound $\lambda_{+,1}$, let $\tilde M_i=a_{+,i+1}M_i=\begin{pmatrix}b_i&-a_{-,i-1}\\a_{+,i+1}&0\end{pmatrix}$, which is analytic in $\theta$, and let $\Lambda(\epsilon)$ be the larger Lyapunov exponent of $\tilde M$ with the phase continued to $\theta+\ii\epsilon$, minus $\log(V/2)$. By Jensen's formula, the average of $\log|\det\tilde M|$ gives
\begin{equation}
B(\epsilon)\equiv\frac{1}{2}\left[\max(|\epsilon|,\kappa(c_+))+\max(|\epsilon|,\kappa(c_-))\right]\le \Lambda(\epsilon).
\end{equation}
For $\epsilon\to\infty$, the entries of $\tilde M$ scale as $e^{\epsilon}$, and the normalized recursion becomes $w_{+,i+1}+w_{+,i-1}=2\cosh p\,w_{+,i}$, so $\Lambda(\epsilon)=\epsilon+p$ for large $\epsilon$. $\Lambda$ is even and convex in $\epsilon$, and piecewise linear with slopes in $\frac{1}{2}\mathbb Z$~\cite{avila2015global,jitomirskaya2012analytic,avila2014complex}. A convex function lies above its asymptote, so {$\Lambda(\epsilon)\ge|\epsilon|+p$} for all $\epsilon$. 
Hence $\Lambda(0)\ge\max\{p,B(0)\}$ and, since {$\lambda_{+,1}=\Lambda(0)-\kappa(c_+)$}, we obtain
\begin{equation}
    \lambda_{+,1}\ge\max\{p-\kappa(c_+),B(0)-\kappa(c_+)\},
\end{equation}
which simplifies to Eq.~\eqref{eq:lam}.

The inequality is tight when the cocycle is not uniformly hyperbolic at $\epsilon=0$. For $\kappa(c_\pm)>0$, the cocycle normalized by {$(a_{+,i+1}a_{-,i-1})^{1/2}$} is an analytic $SL(2,\mathbb C)$ cocycle on the strip $|\epsilon|<\min\kappa(c_\pm)$, and its exponent $\gamma=\Lambda-B$ has integer slope there. If it is not uniformly hyperbolic at $\epsilon=0$, then by Avila's theorem, either $\gamma(0)=0$, which gives $\Lambda(0)=B(0)$, or $\gamma$ is not locally affine at $\epsilon=0$, so that its slope at $0^+$ is positive and equals one, and $\Lambda(\epsilon)=\Lambda(0)+\epsilon$ for $\epsilon>0$. The latter coincides with the asymptote $\epsilon+p$ only if $\Lambda(0)=p$. In both cases, $\Lambda(0)=\max\{p,B(0)\}$. If the cocycle is uniformly hyperbolic, $\Lambda$ is flat near $\epsilon=0$, and only the inequality holds. 
When $\kappa(c_-)=0$ or $\kappa(c_+)=0$, the normalized cocycle is singular on the real axis, so this argument does not apply. We checked Eq.~\eqref{eq:lam} for both signs on the $(\mu,V)$ grids of Fig.~\ref{fig:phase}, including the regions where $\kappa(c_-)=0$ or $\kappa(c_+)=0$, and on random points for several other $(p,\Delta)$. Along the top branch of {topological phase I} at $p=1$, $\Delta=2t$, the bound is generally saturated, with small departures in narrow intervals.

\section{Small-$V$ expansion}
\label{app:small}

{At $V=0$, $\varepsilon_i=-\mu$ at every site, so we drop the site index in Eq.~\eqref{eq:ab} and define $a_\pm\equiv a_{\pm,i}(V=0)=-\mu-e^{p}(t\pm\Delta)$ and $b\equiv b_i(V=0)=-2\mu\cosh p-2t$. The recursion for $w_+$ [Eq.~\eqref{eq:recursion}] then has solutions $w_{+,i}=z^i$ with $a_+z+a_-z^{-1}=b$.}
{For the root of larger modulus, $\lambda_{+,1}(\mu,0)=\log\abs{z}$.}
The clean band edges correspond to $z=s=\pm1$, with $s=+1$ at $\mu_+(0)$ and $s=-1$ at $\mu_-(0)$ {[Eq.~\eqref{eq:clean}]}. {For weak $V$, the Fourier expansion $w_{+,i}=z^i\sum_m c_{+,m}e^{\ii m\theta_i}$ in the potential phase $\theta_i=\phi i+\delta$, with $\phi=2\pi\alpha$, gives}
\begin{equation}\label{eq:small-harmonics}
\begin{split}
    &D_m(z)c_{+,m}+\tfrac V2 G_m(z)(c_{+,m-1}+c_{+,m+1})=0,\\
    &D_m(z)=a_+ze^{\ii m\phi}+a_-z^{-1}e^{-\ii m\phi}-b,\\
    &G_m(z)=ze^{\ii m\phi}+z^{-1}e^{-\ii m\phi}-2\cosh p.
\end{split}
\end{equation}
{Eliminating $c_{+,\pm1}$ gives $D_0=\tfrac{V^2}{4}G_0(G_1/D_1+G_{-1}/D_{-1})$ to second order in $V$. At the clean edge $\mu_0=\mu_s(0)$, $\abs{D_{\pm1}(s)}^2=2(1-\cos\phi)Q(\mu_0)$, where $Q(\mu)=a_+^2-2a_+a_-\cos\phi+a_-^2$. Expanding $D_0$ about $(z,\mu)=(s,\mu_0)$ and using $\log\abs{z}\approx s(z-s)$ gives, for $\mu-\mu_0=\mathcal O(V^2/t)$,}
\begin{equation}
\begin{split}
    &{\lambda_{+,1}(\mu,V)=\frac{\cosh p-s}{e^p\Delta}\biggl[s(\mu-\mu_0)}\\
    &\qquad{{}-V^2\frac{(\cosh p-s\cos\phi)(\mu_0+te^p)}{Q(\mu_0)}\biggr]+\mathcal O[(V/t)^4].}
\end{split}
\end{equation}
{Setting $\lambda_{+,1}(\mu_s(V),V)=0$ gives Eq.~\eqref{eq:muu}.}

\section{Exact solution for $\Delta=t$}
\label{app:dt}

For $\Delta=t$, Eq.~\eqref{eq:A1} for $w_+$ reads 
\begin{equation}
    \varepsilon_i w_{+,i}+2t\rho_{+,i}=0.
\end{equation}
{Substituting} $\rho_{+,i}=-\varepsilon_i w_{+,i}/(2t)$ into {$\rho_{+,i}=w_{+,i+1}+e^{-p}\rho_{+,i+1}$} gives the first-order equation 
\begin{equation}
    (2te^{p}-\varepsilon_{i+1})w_{+,i+1}=-e^{p}\varepsilon_i w_{+,i}.
\end{equation}
Evaluating $\E{\log\abs{w_{+,i+1}/w_{+,i}}}$ with Eq.~\eqref{eq:phase-average} gives Eq.~\eqref{eq:dt}.

The second-order recursion {in} Eq.~\eqref{eq:rec} at $\Delta=t$ has the additional solution with exponent $-p$, which does not satisfy Eq.~\eqref{eq:A1} and is thus unphysical.
Its larger Lyapunov exponent is the larger of $-p$ and $\tilde\lambda_+$ in Eq.~\eqref{eq:dt}. By Eq.~\eqref{eq:pm}, the larger exponent of the recursion for $w_-$ is then at least $p$, consistent with the absence of {topological phase II}.

For $\mu>V$, the critical line is obtained by setting $\tilde\lambda_+=0$, {which gives}
\begin{equation}
    \arccosh[(\mu+2te^{p})/V]=\arccosh(\mu/V)+p,
\end{equation}
namely, $\mu+2te^{p}=\mu\cosh p+\sqrt{\mu^2-V^2}\sinh p$. 
The solution is $\mu_+(V)$ in Eq.~\eqref{eq:dtbound}.

{For $\mu<-V$, we again set $\tilde\lambda_+=0$ in Eq.~\eqref{eq:dt}. This gives $\kappa(\mu+2te^{p})=\kappa(\mu)+p>\kappa(\mu)$. Since the shift $2te^{p}$ is positive, $\kappa$ can increase only if $\mu+2te^{p}>-\mu>V$. Equation~\eqref{eq:kappa} then gives}
\begin{equation}
    \arccosh[(\mu+2te^{p})/V]=\arccosh(-\mu/V)+p.
\end{equation}
{Its solution for $0<V<V_-$ is the left boundary $\mu_-(V)$ in Eq.~\eqref{eq:dtbound}.}

\section{Numerical methods}
\label{app:numerics}

\subsection{Lyapunov exponents}
\label{app:numerics-lyapunov}
We iterate Eq.~\eqref{eq:rec} from a generic initial condition, renormalizing at each step, to compute the Lyapunov exponents.
We exclude the first $500$ iterations from the average to reduce the influence of the initial condition.
The mean logarithmic growth per site over the next $20000$--$80000$ sites gives $\lambda_{\pm,1}$.

\subsection{End modes}
\label{app:numerics-end-modes}
{For open chains with $200\le N\le 800$ sites, we compute the singular value decomposition of $\cA_+$. Its singular values give the excitation energies $\abs{E}$, and its left and right singular vectors give $w_-$ and $w_+$, respectively [Eq.~\eqref{eq:chiral}].}
At $N=200$, we identify a Majorana pair if $\abs{E_0}<10^{-4}t$ and more than half the weight of $w_+$ lies in the first 20 sites and more than half the weight of $w_-$ in the last 20, or vice versa. 
{The orange scale in Fig.~\ref{fig:pq} is used where $\abs{E_0}<10^{-2}t$ and $w_-$ ($w_+$) of the lowest state is concentrated in the first (last) quarter of the chain. Decay rates are linear fits of $\log\abs{w_\pm}$ over the range in which $\abs{w_\pm}>10^{-11}\max\abs{w_\pm}$.}

\section{Gap closing from potential scattering}
\label{app:scattering}
{The topological phase I ending below the self-duality prediction in Fig.~\ref{fig:pdelta}(b) for small $\Delta=0.2t$ is due to the competition between the quasiperiodic potential and the superconducting pairing. 
We estimate the critical potential from Bragg scattering {between states near the Fermi momenta $\pm k_F$}.
{In the plane-wave basis of the clean chain, the cosine potential couples $k$ to $k\pm2\pi\alpha$ with matrix elements of magnitude $V/2$.}
Within the first Brillouin zone, this couples $-k_B$ to $k_B$ {when $2k_B\equiv\pm2\pi\alpha\pmod{2\pi}$. The two positive solutions are $k_B=\pi\alpha$ and $k_B=\pi(1-\alpha)$.}}

{The Fermi momenta of the clean normal chain satisfy $h(\pm k_F)=0$. For weak pairing and $k_B$ close to $k_F$, we retain only $\ket{k_B}$ and $\ket{-k_B}$ in the chiral block $\cA_+$. The diagonal entries come from $\cA_+(k)=h(k)+\ii\Delta(k)$, with $h(k)$ even and $\Delta(k)$ odd [Eqs.~\eqref{eq:hk} and~\eqref{eq:Deltak}]. For either pair, we choose the relative phase of the two states so that both off-diagonal entries from the cosine are $V/2$:}
\begin{equation}
    {\cA_+^{(2)}=\begin{pmatrix}
        h(k_B)+\ii\Delta(k_B) & V/2 \\
        V/2 & h(k_B)-\ii\Delta(k_B)
    \end{pmatrix}.}
\end{equation}
{A zero-energy solution requires $\det\cA_+^{(2)}=0$, so the product of the diagonal entries equals the product of the off-diagonal entries:}
\begin{equation}\label{eq:bragg-gap}
    {(V/2)^2=h(k_B)^2+\Delta(k_B)^2.}
\end{equation}
{At $k_B=k_F$, this condition equates the scattering amplitude $V/2$ to the pairing amplitude $\abs{\Delta(k_F)}$.}

{For $p=q=1$ and $\mu=0$ in Fig.~\ref{fig:pdelta}(b), Eq.~\eqref{eq:hk} gives $k_F=\arccos(e^{-p})\approx1.194$, close to $\pi(1-\alpha)\approx1.200$ but far from $\pi\alpha\approx1.942$. Using $k_B=\pi(1-\alpha)$ and $\Delta=0.2t$ in Eq.~\eqref{eq:bragg-gap} gives $V\approx0.86t$, compared with the numerical transition at $0.87t$.}

\section{Energy-resolved fractal dimensions}\label{app:Dq}
In this section, we define the energy-resolved fractal dimensions $D_{\mathfrak{q}}(E)$. 
At each $(V,\mu)$, we count the positive-energy states, and the energy-resolved IPR {is} quench-averaged over all the IPRs within an energy interval $I(E;\delta E)= (E-\frac{\delta E}{2} , E+\frac{\delta E}{2})$ as
\begin{equation}\label{eq:bulk-quenched}
    \overline{\log\text{IPR}^{(\mathfrak{q})}}(E;\delta E) =\frac{\E{\sum_n \mathbf{1}_{I(E;\delta E)}(E_n) \log \text{IPR}_n^{(\mathfrak{q})}}}{\E{\sum_n \mathbf{1}_{I(E;\delta E)}(E_n)}}.
\end{equation}
Here the indicator function $\mathbf{1}_{I(E;\delta E)}(E')=1$ if $E' \in I(E;\delta E)$ and $0$ otherwise. $\mathbb{E}_\delta$ averages over the modulation offset. 
Therefore, the energy-resolved fractal dimension is obtained from the fitting of the scaling of $\overline{\log\text{IPR}^{(\mathfrak{q})}}(E;\delta E)$ with respect to the system size $N$ as follows
\begin{equation}\label{eq:Dq-fit}
    \overline{\log\text{IPR}^{(\mathfrak{q})}}(E;\delta E) = C_{\mathfrak{q}}(E)-(\mathfrak{q}-1)D_{\mathfrak{q}}(E)\log N.
\end{equation} 
For $\mathfrak{q}\neq1$, {the} energy-resolved fractal dimension $D_{\mathfrak{q}}(E)$ is
\begin{equation}\label{eq:Dq}
    D_{\mathfrak{q}}(E)=-\frac{1}{\mathfrak{q}-1}\lim_{\delta E\rightarrow 0^+}\lim_{N\to\infty}\frac{\overline{\log\text{IPR}^{(\mathfrak{q})}}(E;\delta E)}{\log N}.
\end{equation}
For $\mathfrak{q}=1$, we use the replica trick by taking the limit $\mathfrak{q}\to1$.

{For Eq.~\eqref{eq:bulk-fraction}, let $\chi_{x,n}$ be one if bulk state $n$ has type {$x\in\{\text{multifractal},\text{ergodic},\text{localized}\}$} and zero otherwise. Its contribution to the integrated density of states gives}
\begin{equation}\label{eq:bulk-idos}
    {\mathcal{N}_{x,N}(E)=\frac{1}{N}\E{\sum_n\chi_{x,n}\,\mathbf{1}_{\{E_n\leq E\}}}.}
\end{equation}
{Omitting $\chi_{x,n}$ gives $\mathcal{N}_N(E)$. The density of states per site per unit energy is the distributional derivative}
\begin{equation}\label{eq:bulk-dos}
    {\rho_{x,N}(E)=\frac{d\mathcal{N}_{x,N}}{dE}
    =\frac{1}{N}\E{\sum_n\chi_{x,n}\,\delta(E-E_n)},}
\end{equation}
{where $\delta(\dots)$ is the Dirac delta function.}

\AddToHookNext{env/thebibliography/begin}{\interlinepenalty=10000\relax}
\bibliography{refs}

\end{document}